\documentclass[draft]{agujournal2019}
\usepackage{url} 
\usepackage{lineno}
\usepackage{soul}
\usepackage{natbib}
\usepackage{appendix}

\draftfalse

\journalname{Weather}

\begin{document}


\title{Spotlight: 2026 Atlantic hurricane season}


\authors{C. W. Powell\affil{1}}

\affiliation{1}{ICCS \& DAMTP, University of Cambridge, Cambridge, UK}

\correspondingauthor{Charles Powell}{cwp29@cam.ac.uk}


\begin{abstract}
    The 2026 Atlantic hurricane season was inactive, amid an ongoing strong El Ni\~{n}o (EN) event that contributed to a hostile environment for tropical cyclone activity. The Atlantic atmospheric response was consistent with historical relationships with EN, with some exceptional aspects including record wind shear and an unusually extensive and persistent upper-tropospheric trough. Together, these help to explain the suppression of activity that placed 2026 as the quietest season since 1983. 
\end{abstract}

\section{Season overview}

\begin{figure}
    \centering
    \includegraphics[width=\textwidth]{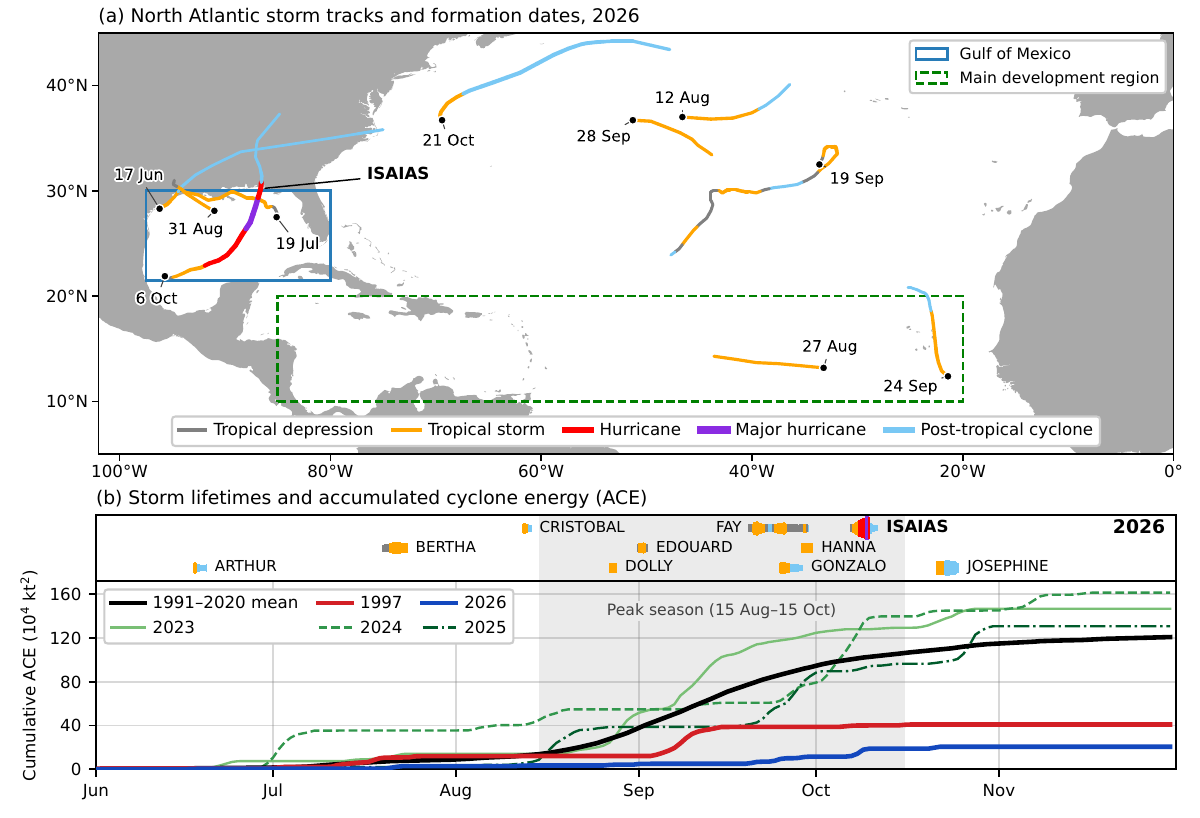}
    \caption{
    North Atlantic tropical cyclone activity in 2026. (a) Tropical cyclone tracks, with formation dates marked. The dashed green box marks the main development region and the solid blue box marks the Gulf of Mexico. We average shear and humidity over these regions in figure~\ref{fig:dists}. (b) Lifecycles of individual storms in 2026 (top) and cumulative ACE for 2023--26 and 1997 (another strong El Ni\~{n}o year) alongside the 1991--2020 mean. Shading indicates the climatological peak of the Atlantic hurricane season from mid-August to mid-October. In both panels, line width represents maximum sustained wind speed. 
    }
    \label{fig:summary}
\end{figure}

In the 2026 North Atlantic hurricane season, 10 named storms formed, of which one (Isaias) intensified to category 3 hurricane strength \citep{nhc2026}. Measured using accumulated cyclone energy (ACE), total basin activity reached 20.6 units, just 17\% of the 1991--2020 mean. Figure~\ref{fig:summary} shows storm lifetimes and cumulative ACE through the season. Remarkably little activity occurred during the climatological peak from mid-August to mid-October. Isaias reached hurricane strength on 8~October, the latest first hurricane of the satellite era \citep{cpc2026Isaias}. The last season to see only one (recorded) hurricane was 1925 \citep{hurdat2}.

The 2026 season coincided with the second-strongest August--October (ASO) El Ni\~{n}o (EN) conditions recorded since 1950, as measured by the Relative Oceanic Ni\~{n}o Index (RONI) \citep{cpcRONI}. Only 1997 ($+2.07\,^{\circ}\mathrm{C}$) exceeds the $+2.01\,^{\circ}\mathrm{C}$ ASO anomaly recorded in 2026. EN conditions typically suppress activity in the Atlantic basin \citep{klotzbach2011}; we assess whether a strong EN alone can explain such a quiet season.

\section{Data and methods}
\label{sec:methods}

We compare 2026 observations of factors that affect cyclogenesis and intensification with climatology and historical relationships with EN.
We calculate ACE from track datasets \citep{landsea2013,sampson2000}. We compute the 850--200\,hPa vertical wind shear, 500\,hPa relative humidity, and a Walker circulation index defined as the difference in ASO mean ascent between the equatorial Pacific and Atlantic. The extent of the tropical upper-tropospheric trough (TUTT) is measured following \citet{wang2020} and its persistence using the longest spell above the calendar-day 75th percentile of extent. These quantities are all calculated for the ASO peak of the hurricane season using data from ERA5 \citep{hersbach2020}. We compute a West African monsoon (WAM) index following \citet{fontaine2008} for July--September (JAS) and track African easterly waves (AEWs) following \citet{bercosHickey2021}, measuring wave amplitude following \citet{klotzbach2025}. For 1979--2025, we regress each index separately on the year and RONI \citep{lheureux2024,cpcRONI}, then compare the 95\% prediction interval with observations. Full index definitions and regression details are available in \ref{app:A}.

\section{The influence of El Ni\~{n}o}

\begin{figure}
    \centering
    \includegraphics[width=\textwidth]{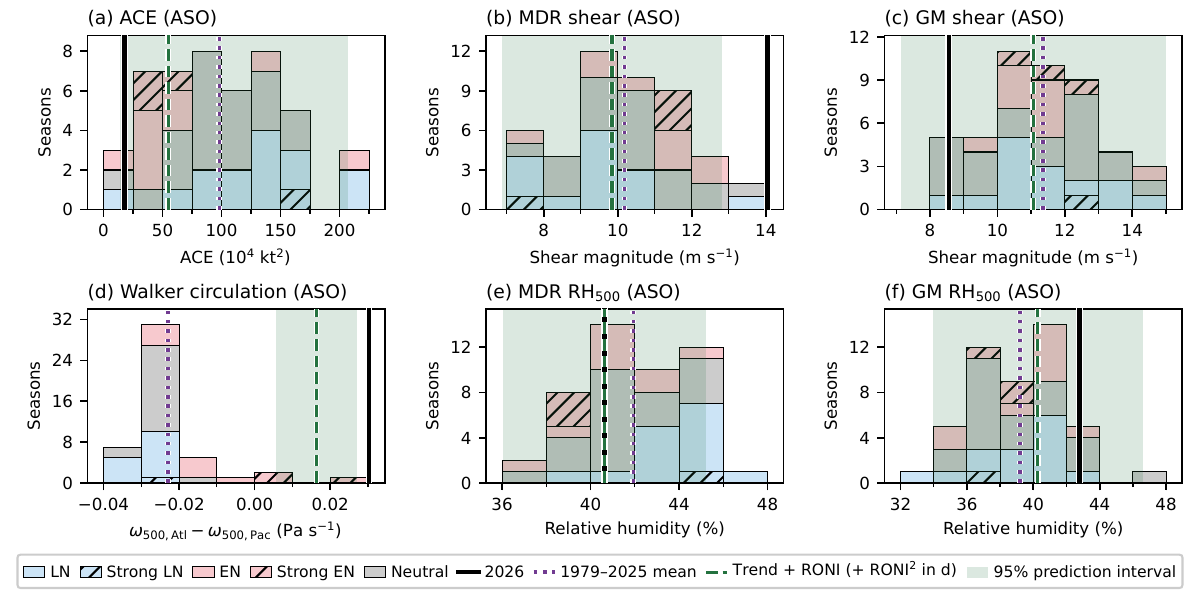}
    \caption{
    Atlantic basin activity and atmospheric conditions in 2026. ASO distributions for 1979--2025 of (a) North Atlantic ACE, (b,~c) 200--850\,hPa VWS over the MDR and GM, (d) the Walker circulation index, and (e,~f) 500\,hPa relative humidity over the MDR and GM. Vertical axes represent the number of seasons. Blue, grey and red shading indicates seasons with La Ni\~na, neutral and EN conditions in ASO, respectively. Hatching identifies strong events. Black lines mark the 2026 observations and dotted purple lines mark the 1979--2025 means. Dashed green lines and green shading show the central estimate and 95\% prediction interval for 2026 given ASO RONI and the historical trend. A quadratic RONI fit is used in (d), otherwise linear -- see \ref{app:A} for details.
    }
    \label{fig:dists}
\end{figure}

The suppression of storm activity in the North Atlantic during EN follows from its impact on the Walker circulation. Under EN, enhanced ascent over the central and eastern Pacific is associated with stronger upper-level westerlies and anomalous descent over the Atlantic main development region (MDR) -- where almost half of all Atlantic tropical cyclones form -- increasing vertical wind shear (VWS) and drying the mid-troposphere \citep{goldenberg1996,klotzbach2011}. 

Figure~\ref{fig:dists} shows 2026 observations and historical distributions of ACE, VWS and relative humidity in the MDR and Gulf of Mexico (GM), and the Walker circulation index, with the prediction interval from RONI and the historical trend. ACE in 2026 falls near the lower limit of the interval,  which is notably wide, covering 43 of the 47 previous ASO activity totals -- illustrating the variability that complicates seasonal forecasts of hurricane activity. 

The ASO Walker circulation index sits outside both the EN prediction interval and the historical range. Unusually strong ascent in the central Pacific accounts for most of the anomaly, though ascent over the equatorial Atlantic also weakens relative to its historical mean, as expected during EN. In the MDR, drying was consistent with EN, and VWS was exceptionally strong, acting to limit cyclogenesis by disrupting the organisation of developing storms \citep{riosBerrios2024}.

The strongest EN-related anomalies tend to lie south of the GM, meaning no clear relationship between relative humidity, VWS and EN exists there. In 2026, shear was weak and the environment was more humid than usual, consistent with the (relative) concentration of activity in the GM that accounted for half of total season ACE compared to a climatological average of around $10$\%.

\section{Upper-level trough and vertical wind shear}

\begin{figure}
    \centering
    \includegraphics[width=\textwidth]{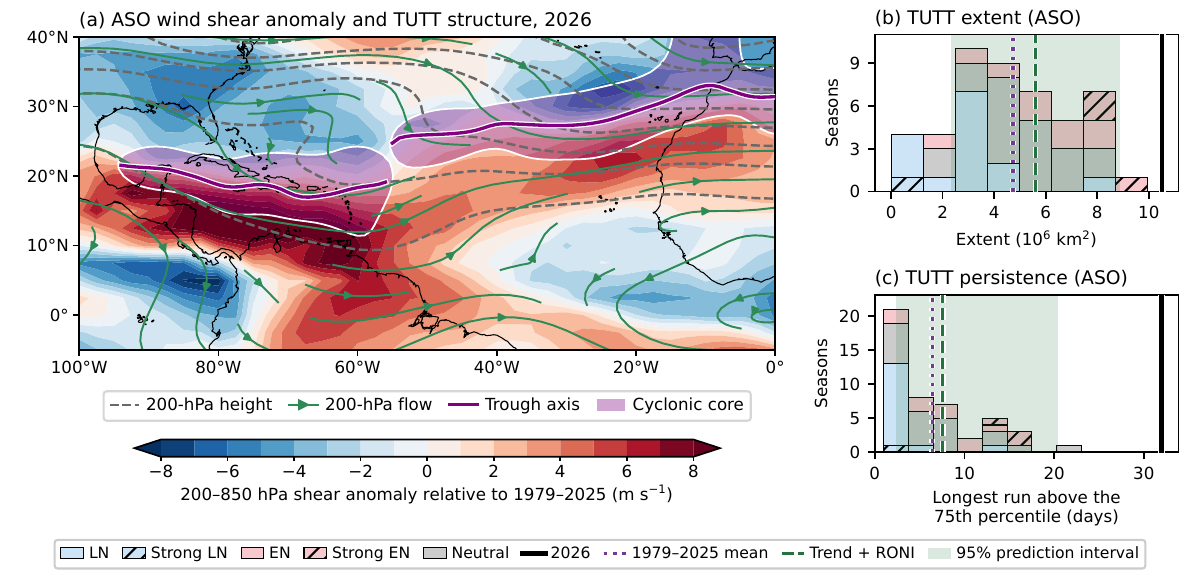}
    \caption{
    TUTT structure, influence on VWS, and persistence in 2026. (a) ASO 2026 VWS anomalies relative to 1979--2025. Green streamlines show the mean 200\,hPa flow. Dashed grey contours show geopotential height at 30\,m intervals. The purple lines approximately indicate the axis of the TUTT. Purple shading marks the TUTT cyclonic core, defined here as the area around these maxima where $\zeta\geq5\times10^{-6}\,\mathrm{s}^{-1}$. (b) Equatorward extent of the TUTT in the ASO mean circulation. (c) Longest run of days with TUTT extent above its calendar-day 75th percentile. Histograms and markers in (b,~c) follow figure~\ref{fig:dists}.
    }
    \label{fig:tutt}
\end{figure}

A TUTT is a prominent feature of the summertime upper-level circulation in the Atlantic basin, generally extending from the southern GM to south of the Azores \citep{wang2020,chang2023}. Figure~\ref{fig:tutt} shows the TUTT and VWS anomaly in place during ASO in 2026, with the upper-level flow overlaid and the regression analysis for the TUTT extent and persistence, which shows the TUTT covered an anomalously large area -- more than twice the mean ASO extent -- and was unusually persistent. Along its southern flank, strengthened upper-level westerlies increased VWS in the MDR: August and September both registered record shear, coinciding with two unusually long spells of anomalously large trough extent. Between 25~August and 24~September, the TUTT exceeded the 75th percentile of extent on 28 of the climatologically most active 31 days; ACE reached just 7\% of the climatological average for this period. In contrast, anomalous upper-level easterlies along the northern flank of the TUTT and its exceptional westward extent weakened shear over the GM.

Whilst figure~\ref{fig:tutt} suggests the TUTT is the principal regional cause of the exceptional VWS in the MDR, note that EN can reinforce the trough by shifting Pacific convection eastward, placing cyclonic upper-level winds over the Atlantic. Enhanced convection also offers a possible link from EN to Rossby wave breaking in the western Atlantic that can sustain the trough \citep{chang2023, chang2023mjo}.

\section{West African Monsoon and easterly waves}

Alongside a potential influence on the TUTT, EN has teleconnections with the WAM. The monsoon interacts with the African easterly jet to produce AEWs that act as precursor disturbances for around 60\% of Atlantic tropical cyclones \citep{russell2017}. Typically, EN weakens the WAM and consequently AEW amplitudes \citep{joly2009,lawton2025}. 
Weak AEWs are more susceptible to a hostile Atlantic environment and therefore less likely to intensify into storms \citep{bercosHickey2024}. 

\begin{figure}
    \centering
    \includegraphics[width=\textwidth]{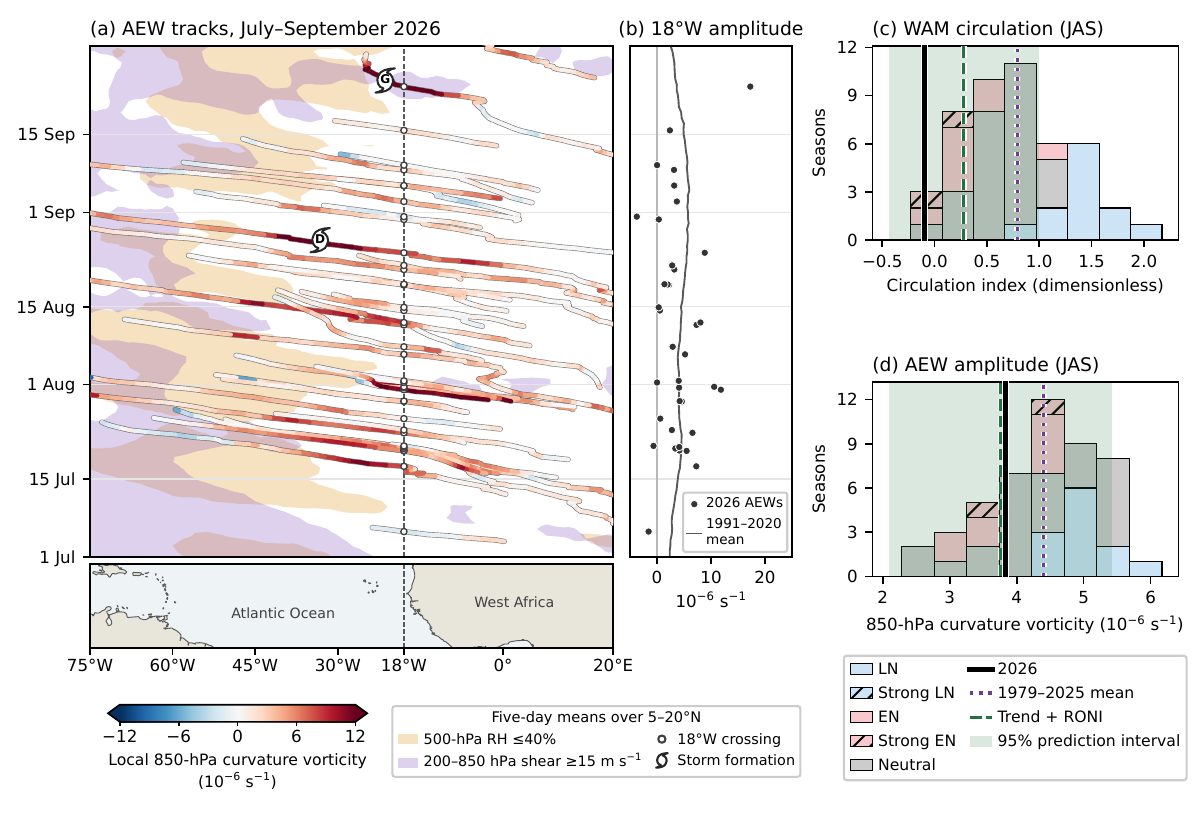}
    \caption{
    Propagation and strength of precursor disturbances in 2026. (a) AEW tracks in JAS 2026 with amplitude represented by local 850\,hPa curvature vorticity. Cyclone symbols mark the formation of tropical storms. Shading indicates 500\,hPa relative humidity $\le 40$\% (brown) and VWS $\geq 15$\,m\,s$^{-1}$ (purple) using 5-day centred means over $5^\circ$--$20^\circ\mathrm{N}$. (b) AEW amplitude at $18^\circ\mathrm{W}$ compared to the 1991--2020 climatological mean (15-day centred window). (c,~d) JAS distributions of WAM circulation index and mean AEW amplitude at $18^\circ\mathrm{W}$. Histograms and markers follow figure~\ref{fig:dists}, except using JAS instead of ASO. 
    }
    \label{fig:wam}
\end{figure}

Figure~\ref{fig:wam} shows AEW tracks and regression for both JAS indices. The WAM circulation ranks fourth weakest since 1979, with AEW amplitudes often below the historical mean, both consistent with EN. AEWs are exposed to the dry environment and exceptional VWS in the Atlantic, likely preventing development of these waves into tropical storms.

\section{Conclusions}

Strong EN conditions help to explain the quiet Atlantic season. Even for such a strong event, however, the atmospheric response was remarkably hostile for tropical cyclones. The Walker circulation exceeded historical expectations, contributing to a dry, strong-shear environment in the MDR. An exceptionally extensive and persistent TUTT likely explains the strong shear. Alongside a disrupted WAM, there was little opportunity for already-weak precursor disturbances to intensify. However, the unusually far-reaching TUTT weakened shear in the GM, allowing a few storms and the only hurricane of 2026 to form.

\section*{Data availability statement}
All data used is publicly available from the following sources.
 \begin{itemize} 
    \item Atlantic Hurricane Database (HURDAT2), available from the National Hurricane Center (NHC) (\url{https://www.nhc.noaa.gov/data/hurdat/})
    \item NHC best tracks available on 21~December 2026 (\url{https://www.nhc.noaa.gov/data/tcr/?season=2026&basin=atl})
    \item Automated Tropical Cyclone Forecast (ATCF) system best-track (btk) files, available from the NHC FTP server (\url{https://ftp.nhc.noaa.gov/atcf/btk/})
    \item Fifth generation of ECMWF atmospheric reanalyses of the global climate (ERA5), obtained from the Copernicus Climate Change Service  (C3S) (\url{https://cds.climate.copernicus.eu})
    \item National Oceanic and Atmospheric Administration Relative Oceanic Ni\~no Index (RONI) (\url{https://www.cpc.ncep.noaa.gov/products/analysis_monitoring/enso/roni/})
 \end{itemize} 

\section*{Acknowledgements}
This work is part of the InSPIRe project, supported by a philanthropic donation from Inigo Limited. The author is grateful for discussions with Alison Ming and the catastrophe research team at Inigo, including Ruth Petrie, Aidan Starr, and Ludovico Nicotina.

\bibliography{bibliography}

\appendix
\section{Detailed methods}
\label{app:A}

\begin{figure}
    \centering
    \includegraphics[width=\textwidth]{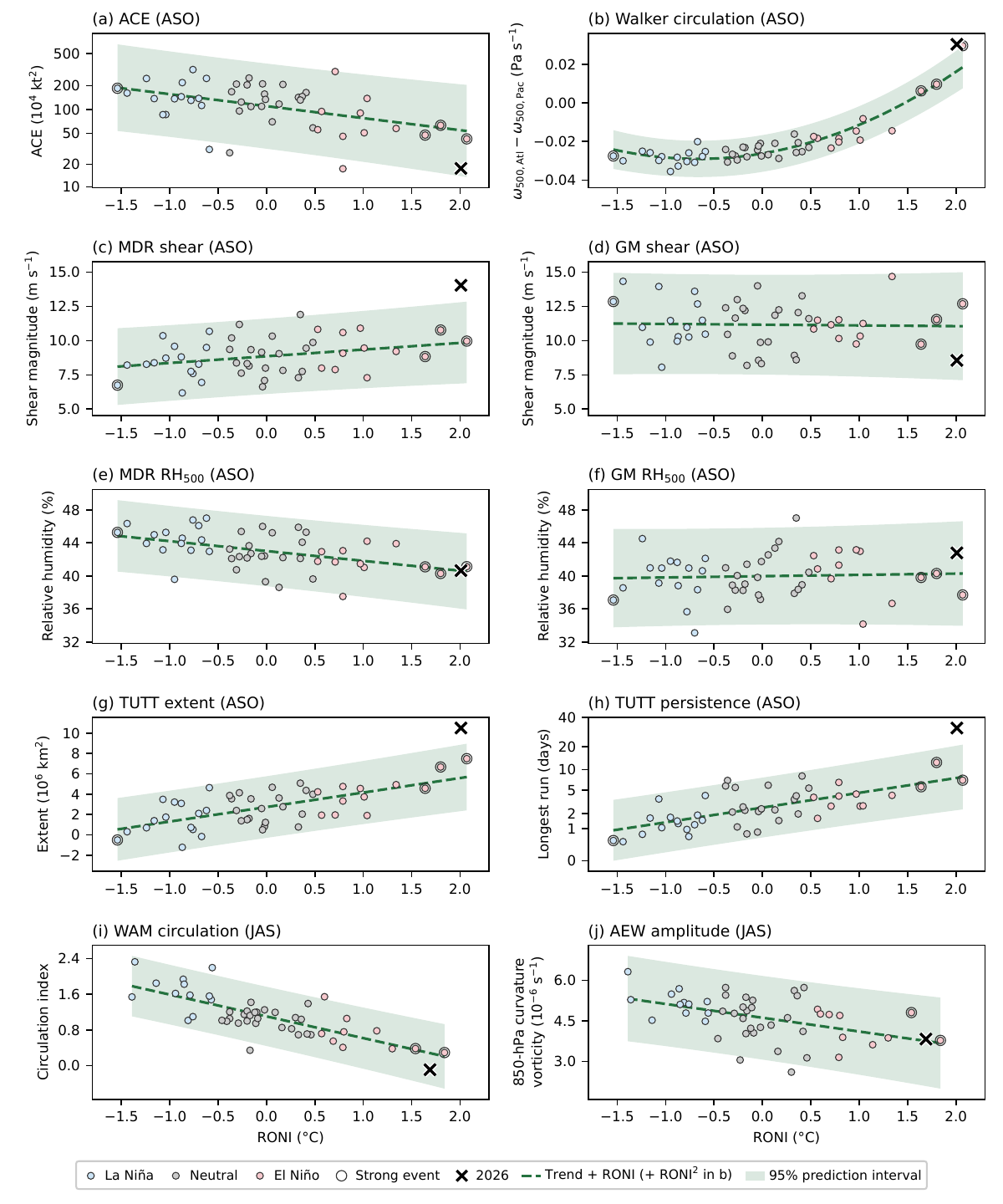}
    \caption{
    Relationships between RONI and environmental factors influencing storm activity during (a--h) ASO and (i,~j) JAS.
    Blue, grey and red circles represent La Ni\~na, neutral and El Ni\~no seasons during 1979--2025, respectively. Double rings identify strong events with $|\mathrm{RONI}| \geq 1.5\,^\circ\mathrm{C}$.
    We adjust historical observations to 2026 using the fitted linear trend for each index. Black crosses mark the 2026 observations.
    Dashed green lines and green shading show the regression estimates and corresponding 95\% prediction intervals for 2026, respectively.
    The vertical axes in (a) and (h) use logarithmic and log-odds scales, respectively, with labels in the original units.
    }
    \label{fig:regression}
\end{figure}

In this article we use a regression analysis to examine the role of EN in suppressing activity, comparing 2026 observations with the historical relationship between factors influencing storm activity and EN. For 1979--2025, we regress \(\log(1+\mathrm{ACE})\) and each environmental index separately on the year and RONI \citep{lheureux2024,cpcRONI}. The ACE regression is converted back to usual ACE units for plotting. We focus on ASO as the peak of the Atlantic hurricane season, except for the WAM and AEWs, for which we use JAS as the period when the WAM is most active. The 95\% prediction intervals include residual variability across all 47 seasons and uncertainty in the fitted coefficients. All regressions use a linear RONI term, and the Walker index also includes a quadratic term. This reduces root-mean-square prediction error for the Walker index by 33\% in a validation test, where we omit five-year periods in turn, fit the regressions to remaining years and predict values for the omitted years. Figure~\ref{fig:regression} shows relationships between RONI and the indices defined below.

ACE is calculated from best tracks and operational estimates. For 2026 we use National Hurricane Center (NHC) best tracks available on 21~December and operational tracks from the Automated Tropical Cyclone Forecasting System (ATCF) for the remaining storms \citep{nhc2026,atcf2026}. ACE is defined as the sum of the squared six-hourly maximum sustained winds in knots, divided by \(10^4\). We include all storms with winds of at least 34\,kt.

We quantify the Walker circulation using ERA5 500\,hPa pressure velocity within \(5^\circ\) of the equator, then subtract the Pacific mean (\(170^\circ\)--\(120^\circ\mathrm{W}\)) from the Atlantic mean (\(85^\circ\)--\(20^\circ\mathrm{W}\)). We also use ERA5 \citep{hersbach2020} for 500\,hPa relative humidity and 850--200\,hPa vertical wind shear (VWS). We calculate VWS from the magnitude of the difference between the monthly mean wind vectors. We weight the monthly diagnostics by the number of days in each month. The main development region spans \(10^\circ\)--\(20^\circ\mathrm{N}\), \(85^\circ\)--\(20^\circ\mathrm{W}\). The Gulf of Mexico spans \(21.5^\circ\)--\(30^\circ\mathrm{N}\), \(97.5^\circ\)--\(80^\circ\mathrm{W}\).

Alongside basin-wide conditions, we highlight the role of a tropical upper-tropospheric trough (TUTT). We use meridional maxima in smoothed 200\,hPa relative vorticity to identify the TUTT axis \citep{wang2016} and measure its extent from the equatorward penetration of geostrophic westerlies \citep{wang2020} between \(100^\circ\mathrm{W}\) and \(0^\circ\). We use the \(1\,\mathrm{m\,s}^{-1}\) boundary connected to \(60^\circ\mathrm{N}\) and fix the Coriolis parameter at its value at \(15^\circ\mathrm{N}\). Extent is the area between this boundary and a reference latitude of $17.1^\circ\mathrm{N}$, the zonal mean of the boundary in the 1991--2020 ASO climatology. Persistence is measured by the longest spell above the calendar-day 75th percentile of extent. We calculate this percentile from daily extents within 15 days of each date in 1979--2025. We fit the longest spell of \(d\) days as \(\log[(d+0.5)/(92-d+0.5)]\) and convert back to days for plotting.

We use a WAM circulation index following \citet{fontaine2008}. We average daily 925\,hPa wind speed and 200\,hPa zonal wind over \(3^\circ\)--\(13^\circ\mathrm{N}\), \(20^\circ\mathrm{W}\)--\(20^\circ\mathrm{E}\). We standardise each series using June--October days in 1991--2020 and subtract the upper-level term from the lower-level term. We take the JAS mean of the difference.

We track AEWs with six-hourly ERA5 winds at 850, 700 and 600\,hPa on a \(1^\circ\) grid \citep{bercosHickey2021}. We initialise tracks at maxima in smoothed 700\,hPa curvature vorticity above \(2\times10^{-6}\,\mathrm{s}^{-1}\). The tracker uses a 550\,km tracking radius and an 825\,km radius to smooth vorticity. We retain tracks that last at least 48 hours and travel at least \(15^\circ\) in total. They start east of or at \(8^\circ\mathrm{W}\) and reach \(20^\circ\mathrm{W}\). Tracks are coloured in figure~\ref{fig:wam} by the mean signed 850\,hPa curvature vorticity for each six-hour segment \citep{klotzbach2025}. Cyclone symbols mark the first NHC tropical-storm fixes. We measure amplitude at each wave's first westward crossing of \(18^\circ\mathrm{W}\).

\end{document}